\documentclass[preprint,12pt,authoryear]{elsarticle}

\usepackage{amsmath,amssymb,amsthm}
\usepackage{bm,mathtools}
\usepackage{graphicx}
\usepackage{booktabs,array,tabularx}
\usepackage{xurl}
\usepackage{pdflscape}
\usepackage{caption}
\usepackage[hidelinks]{hyperref}
\usepackage{etoolbox}
\makeatletter
\apptocmd{\@lbibitem}{\ifstrequal{#2}{Oizumi2026Data}{[dataset]\space}{}}{}{\PackageError{TPB}{Dataset bibliography marker patch failed}{}}
\makeatother

\newtheorem{theorem}{Theorem}

\newtheorem{corollary}{Corollary}
\theoremstyle{definition}

\theoremstyle{remark}

\journal{Theoretical Population Biology}

\begin{document}
\begin{frontmatter}

\title{A Biological Reinterpretation of Next-Generation Elasticity: The Most Frequent Life Histories in Generational Cycles}

\author{Ryo Oizumi\corref{cor1}}
\ead{ooizumi-ryou@ipss.go.jp}
\cortext[cor1]{Corresponding author: Ryo Oizumi.}
\affiliation{organization={International Relations, National Institute of Population and Social Security Research},
             addressline={2-2-3 Uchisaiwai-cho, Chiyoda-ku},
             city={Tokyo},
             postcode={100-0011},
             country={Japan}}

\begin{abstract}
Understanding how individual life histories collectively shape the long-term structure of populations is a fundamental problem in population biology. In this study, we establish a biological interpretation of the elasticity of the spectral radius of the next-generation matrix through the genealogical structure of stable populations. Each element of the next-generation matrix characterizes a life history connecting the initial states of two successive generations. By combining genealogical representations of the stable population distribution and reproductive values with the first-return decomposition, we demonstrate that next-generation elasticity equals the expected number of occurrences of a life history within a generational cycle divided by the mean recurrence generation. Although the expected number of occurrences depends on the reference state, this relative frequency is independent of that state, allowing us to identify the most frequent life histories constituting generational cycles. An application to internal migration among the 47 prefectures of Japan in 2010, 2015, and 2020 reveals that the state with the largest stable population, the state with the shortest mean recurrence generation, and the state associated with the most frequent life history need not coincide. Furthermore, differences in mean recurrence generations give rise to substantial differences in the expected extent of genealogical connections across regions. These findings provide a theoretical basis for understanding population dynamics not only in terms of the abundance and distribution of individuals but also in terms of the frequencies of the life histories through which populations are reproduced across generations.
\end{abstract}


\end{frontmatter}

\section{Introduction}

Understanding how individual life histories collectively determine the long-term dynamics of populations is a fundamental problem in population biology. Matrix population models provide a mathematical framework for investigating this problem by describing population dynamics in terms of demographic processes such as survival, growth, reproduction, and transitions among individual states \citep{Leslie1945,Caswell2001}. Under constant demographic conditions, the dominant eigenvalue of a population projection matrix determines asymptotic population growth, whereas the corresponding right and left eigenvectors characterize the stable population structure and reproductive values, respectively. Sensitivity and elasticity analyses have been developed to investigate how changes in individual demographic processes affect these population-level properties. In particular, elasticity has become a fundamental measure for evaluating the relative importance of demographic processes in determining population growth \citep{deKroon1986,deKroon2000}.

Elasticity analysis has been extensively applied to the study of life histories, comparative demography, and population conservation. \citet{Crouse1987} employed a stage-structured population model to investigate conservation strategies for loggerhead sea turtles. \citet{Silvertown1993} characterized differences among plant life histories through the relative contributions of recruitment, stasis, and progression to population growth. \citet{FrancoSilvertown2004} further developed comparative demography based on the elasticities of survival, growth, and reproduction. These studies demonstrate that elasticity provides a quantitative basis for understanding the relationships between individual demographic processes and population-level dynamics. An associated biological question is how frequently individual life histories occur along the genealogical lineages through which populations are reproduced across generations.

The importance of genealogical lineages in understanding population dynamics has also been demonstrated in theoretical and experimental studies of cellular populations. \citet{Wakamoto2012} developed an optimal lineage principle for age-structured populations, relating the response of population growth to changes in age-specific mortality and reproduction to age statistics along genealogical lineages, and examined their theoretical predictions using bacterial populations. \citet{KobayashiSughiyama2015} investigated the relationship between fitness, phenotypic switching, and environmental information through a pathwise formulation of population dynamics. \citet{Sughiyama2019} further developed a pathwise formulation for multitype age-structured populations and established a relationship between the response of population growth and retrospective lineage statistics. Meanwhile, advances in single-cell observations have enabled the quantification of fitness landscapes and selection on phenotypic traits from genealogical data \citep{Nozoe2017,Yamauchi2022}. These developments demonstrate the importance of understanding population dynamics not only through the distribution of individuals at a given time but also through the histories of the lineages constituting a population.

In matrix population theory, genealogical interpretations of population-level quantities have also been developed through Markov chains representing transitions along lineages. \citet{BienvenuLegendre2015} investigated generation time using this framework, and \citet{BienvenuEtAl2017} elucidated the relationships among genealogical dynamics, stable population structures, reproductive values, and elasticities. In the present study, we focus on genealogical structures represented by the next-generation matrix, which integrates demographic processes occurring throughout individual lifetimes into reproductive relationships between successive generations. The next-generation matrix has been extensively investigated in mathematical demography and epidemiology, particularly in relation to the basic reproduction number and population growth \citep{Rogers1975,Inaba2017}. Each element of the next-generation matrix characterizes a life history connecting the initial states of two successive generations. Its powers therefore describe genealogical pathways extending across multiple generations.

\citet{Oizumi2022} developed genealogical representations of the stable population structure and reproductive values through series expansions of the eigenvectors associated with the next-generation matrix. Building on these representations, \citet{Oizumi2026} introduced the mean recurrence generation, defined as the expected number of generations required for a genealogical lineage to return to its initial state for the first time. This quantity characterizes the temporal extent of generational cycles in units of generations. However, understanding the genealogical structure of a stable population requires knowledge not only of the length of generational cycles but also of their composition. In particular, which life histories occur most frequently within these cycles? How does their expected number of occurrences depend on the initial state from which a genealogical lineage originates? Answering these questions provides a basis for understanding the life histories through which stable populations are formed and maintained.

In this study, we establish a biological interpretation of next-generation elasticity, defined as the proportional response of the spectral radius of the next-generation matrix to a proportional change in one of its elements. By combining the genealogical representations of the eigenvectors with the first-return decomposition, we demonstrate that next-generation elasticity equals the ratio of the expected number of occurrences of a life history within a generational cycle to the mean recurrence generation. Although the expected number of occurrences depends on the reference state, this ratio is independent of the reference state, allowing us to identify the most frequent life histories constituting generational cycles. We apply this framework to internal migration among the 47 prefectures of Japan using demographic data from 2010, 2015, and 2020 under both observed and replacement-level demographic conditions. Through this application, we investigate the relationships among stable population structures, mean recurrence generations, and the frequencies of life histories. The present framework connects elasticity analysis with the genealogical composition of stable populations, thereby providing a theoretical basis for understanding how individual life histories collectively shape the long-term structure of populations.

\section{Multistate Leslie Matrix Models}
\label{sec:multistate_leslie}
\subsection{Population Structure and Dynamics}
\label{subsec:population_dynamics}
We consider a discrete-time structured population
in which individuals are characterized by their age
and state. Let $t$ denote time,
$a \in \{0,1,\ldots,\omega-1\}$ denote age,
and $i \in \{1,\ldots,n\}$ denote the state
of an individual, where $\omega-1$ is the maximum
age and $n$ is the number of possible states.
Let $P_t(a,i)$ denote the size of the cohort
of age $a$ in state $i$ at time $t$.

Let $k_{ij}(a)$, with $0 \leq k_{ij}(a) \leq 1$,
denote the survival-adjusted state transition
probability from state $j$ at age $a$ to state $i$
at age $a+1$. Since these transition probabilities
incorporate survival, they satisfy
\begin{equation}
    \sum_{i=1}^{n} k_{ij}(a) \leq 1.
\end{equation}
The aging and state transition processes are
described by
\begin{equation}
    P_{t+1}(a+1,i)
    =
    \sum_{j=1}^{n} k_{ij}(a)P_t(a,j),
    \label{eq:aging_transition}
\end{equation}
for $a=0,1,\ldots,\omega-2$ and $i=1,\ldots,n$.

Furthermore, let $f_{ij}(a) \geq 0$ denote
the fertility rate at which an individual of
age $a$ in state $j$ produces offspring whose
initial state is $i$.
The reproduction process is described by
\begin{equation}
    P_{t+1}(0,i)
    =
    \sum_{a=0}^{\omega-1}
    \sum_{j=1}^{n}
    f_{ij}(a)P_t(a,j),
    \label{eq:reproduction}
\end{equation}
for $i=1,\ldots,n$.

\begingroup
\raggedright
\subsection{Stable Population Structure, Reproductive Values, and the Next-Generation Matrix}
\label{subsec:eigensystem}
\endgroup

Following the framework of multistate population
models developed in multiregional mathematical
demography \citep{Rogers1975}, we consider the
stable population structure and reproductive
values associated with the population dynamics
defined in the preceding subsection.

Let $\lambda>0$ denote the dominant eigenvalue
of the multistate Leslie matrix, and let $w(a,i)$
and $v(a,i)$ denote the corresponding components
of the nonnegative right and left eigenvectors,
representing the stable population structure
and reproductive value, respectively.

The stable population structure satisfies
\begin{equation}
    \lambda w(a+1,i)
    =
    \sum_{j=1}^{n} k_{ij}(a)w(a,j),
    \label{eq:right_eigenvector}
\end{equation}
for $a=0,1,\ldots,\omega-2$, and
\begin{equation}
    \lambda w(0,i)
    =
    \sum_{a=0}^{\omega-1}
    \sum_{j=1}^{n}
    f_{ij}(a)w(a,j).
    \label{eq:right_eigenvector_birth}
\end{equation}

Similarly, the reproductive values satisfy
\begin{equation}
    \lambda v(a,j)
    =
    \sum_{i=1}^{n} k_{ij}(a)v(a+1,i)
    +
    \sum_{i=1}^{n} f_{ij}(a)v(0,i),
    \label{eq:left_eigenvector}
\end{equation}
for $a=0,1,\ldots,\omega-2$, with the terminal
condition
\begin{equation}
    \lambda v(\omega-1,j)
    =
    \sum_{i=1}^{n}
    f_{ij}(\omega-1)v(0,i).
    \label{eq:left_eigenvector_terminal}
\end{equation}

To describe the life history of an individual,
we introduce the survival-adjusted transition
kernel $K_{ij}(a\mid s)$, which represents the
probability that an individual in state $j$
at age $s$ survives to age $a$ and occupies
state $i$.

The kernel is recursively defined by
\begin{equation}
    K_{ij}(a+1\mid s)
    =
    \sum_{h=1}^{n}
    k_{ih}(a)K_{hj}(a\mid s),
    \label{eq:transition_kernel}
\end{equation}
for $0\leq s\leq a\leq\omega-2$, with the
initial condition
\begin{equation}
    K_{ij}(s\mid s)=\delta_{ij},
    \label{eq:transition_kernel_initial}
\end{equation}
where $\delta_{ij}$ denotes the Kronecker delta.

By solving Eq.~\eqref{eq:right_eigenvector}
recursively, the stable population structure
at age $a$ can be expressed in terms of its
components at age zero as
\begin{equation}
    w(a,i)
    =
    \lambda^{-a}
    \sum_{j=1}^{n}
    K_{ij}(a\mid 0)w(0,j).
    \label{eq:right_eigenvector_kernel}
\end{equation}

Substituting
Eq.~\eqref{eq:right_eigenvector_kernel}
into Eq.~\eqref{eq:right_eigenvector_birth}
yields
\begin{equation}
    w(0,i)
    =
    \sum_{j=1}^{n}
    \left[
        \sum_{a=0}^{\omega-1}
        \lambda^{-a-1}
        \sum_{h=1}^{n}
        f_{ih}(a)K_{hj}(a\mid 0)
    \right]w(0,j).
    \label{eq:renewal_eigenvector}
\end{equation}

We thus define
\begin{equation}
    \psi_{ij}(\lambda)
    :=
    \sum_{a=0}^{\omega-1}
    \lambda^{-a-1}
    \sum_{h=1}^{n}
    f_{ih}(a)K_{hj}(a\mid 0),
    \label{eq:life_history}
\end{equation}
and the next-generation matrix discounted
by $\lambda$ as
\begin{equation}
    \Psi(\lambda)
    :=
    \left(\psi_{ij}(\lambda)\right)_{1\leq i,j\leq n}.
    \label{eq:next_generation_matrix}
\end{equation}

Let
\begin{equation}
    \boldsymbol{w}(a)
    :=
    \left(
        w(a,1),\ldots,w(a,n)
    \right)^{\top}.
\end{equation}
Equation~\eqref{eq:renewal_eigenvector}
can then be written as
\begin{equation}
    \boldsymbol{w}(0)
    =
    \Psi(\lambda)\boldsymbol{w}(0).
    \label{eq:right_eigenvector_ngm}
\end{equation}

Similarly, by solving
Eq.~\eqref{eq:left_eigenvector}
backward with the terminal condition
given by Eq.~\eqref{eq:left_eigenvector_terminal},
the reproductive value of an individual
in state $j$ at age $s$ can be expressed as
\begin{equation}
    v(s,j)
    =
    \sum_{i=1}^{n} v(0,i)
    \sum_{a=s}^{\omega-1}
    \lambda^{-(a-s+1)}
    \sum_{h=1}^{n}
    f_{ih}(a)K_{hj}(a\mid s).
    \label{eq:left_eigenvector_kernel}
\end{equation}

In particular, setting $s=0$ yields
\begin{equation}
    v(0,j)
    =
    \sum_{i=1}^{n}
    v(0,i)\psi_{ij}(\lambda).
\end{equation}

Let
\begin{equation}
    \boldsymbol{v}(a)
    :=
    \left(
        v(a,1),\ldots,v(a,n)
    \right).
\end{equation}
We consequently obtain
\begin{equation}
    \boldsymbol{v}(0)
    =
    \boldsymbol{v}(0)\Psi(\lambda).
    \label{eq:left_eigenvector_ngm}
\end{equation}

These representations of stable population
structure and reproductive values follow the
framework of \citet{Inaba1986} and
\citet{Oizumi2022}.

Throughout this study, we assume that
$\Psi(\lambda)$ is irreducible.
Since $\boldsymbol{w}(0)$ is a nonzero
nonnegative eigenvector of $\Psi(\lambda)$,
the Perron--Frobenius theorem implies that
\begin{equation}
    \rho(\Psi(\lambda))=1,
    \label{eq:spectral_radius_ngm}
\end{equation}
where $\rho(\cdot)$ denotes the spectral radius.

The spectral radius of the next-generation matrix evaluated at $\lambda=1$ corresponds to the basic reproduction number $R_0$ \citep[Chapter~9, Section~9.2.1]{Inaba2017}, that is, $R_0=\rho(\Psi(1))$. Here, $\lambda=1$ specifies the argument at which the next-generation matrix is evaluated; it does not imply that the population growth factor under the demographic conditions considered is unity.

The element $\psi_{ij}(\lambda)$ represents
the discounted lifetime reproductive
contribution to offspring in initial state $i$
by an individual whose life begins in state $j$.
It incorporates survival, state transitions,
and reproduction throughout the individual's
lifetime.

Thus, each element of the next-generation
matrix characterizes a life history connecting
the initial states of two successive generations.

Following the genealogical representation
developed by \citet{Oizumi2022}, we express
the stable population structure and reproductive
values at age zero in terms of the elements
of $\Psi(\lambda)$.

Let $\ell\in\{1,\ldots,n\}$ be an arbitrarily chosen state, hereafter referred to as the reference state. In the genealogical decomposition below, the reference state is excluded from the intermediate states of the genealogical paths.

For $m\geq 1$, we define
\begin{equation}
    \psi_{ij}^{\ell}(m,\lambda)
    :=
    \sum_{i_1,\ldots,i_m
        \in \{1,\ldots,n\}\setminus\{\ell\}}
    \psi_{ii_1}(\lambda)
    \psi_{i_1i_2}(\lambda)
    \cdots
    \psi_{i_mj}(\lambda),
    \label{eq:genealogical_contribution}
\end{equation}
with
\begin{equation}
    \psi_{ij}^{\ell}(0,\lambda)
    :=
    \psi_{ij}(\lambda).
    \label{eq:genealogical_contribution_initial}
\end{equation}

The quantity $\psi_{ij}^{\ell}(m,\lambda)$
represents the discounted reproductive
contribution of genealogies originating
from state $j$ and reaching state $i$
after $m+1$ generations, without passing
through the reference state $\ell$ in
any intermediate generation.

The initial and final states, $j$ and $i$,
are allowed to coincide with the reference
state $\ell$.

By setting $\ell=j$, the stable distribution
of initial states is represented, up to
normalization, by
\begin{equation}
    w(0,i)
    =
    w(0,j)
    \sum_{m=0}^{\infty}
    \psi_{ij}^{j}(m,\lambda),
    \label{eq:right_genealogical_expansion}
\end{equation}
where $w(0,j)>0$ is an arbitrary normalization
constant.

Similarly, by setting $\ell=i$, the reproductive
value of an individual whose life begins in
state $j$ is given by
\begin{equation}
    v(0,j)
    =
    v(0,i)
    \sum_{m=0}^{\infty}
    \psi_{ij}^{i}(m,\lambda),
    \label{eq:left_genealogical_expansion}
\end{equation}
where $v(0,i)>0$ is an arbitrary normalization
constant.

The convergence of these series follows from
the fact that the spectral radius of any
nonempty proper principal submatrix of the
irreducible nonnegative matrix $\Psi(\lambda)$
is strictly less than unity.

In particular, by setting $i=j=\ell$,
we obtain
\begin{equation}
    \sum_{m=0}^{\infty}
    \psi_{\ell\ell}^{\ell}(m,\lambda)
    =
    1.
    \label{eq:genealogical_normalization}
\end{equation}

Each term in
Eq.~\eqref{eq:genealogical_normalization}
represents the discounted reproductive
contribution of genealogies that return
to their initial state $\ell$ for the first
time after $m+1$ generations.

Hence, the genealogical representations of
stable population structure and reproductive
values provide a framework for describing
generational cycles in terms of the life
histories that constitute them.

\begingroup
\raggedright
\subsection{Recurrence Generation Numbers and the
Reinterpretation of Next-Generation Elasticity through the Most
Frequent Life Histories}
\label{subsec:genealogical_elasticity}
\par
\endgroup

Based on the first-return decomposition of
genealogies, \citet{Oizumi2026} introduced the
mean recurrence generation, which represents
the expected number of generations required
for a genealogy to return to its initial state
for the first time.

Using the notation introduced in the preceding
subsection, the mean recurrence generation
associated with state $\ell$ is given by
\begin{equation}
    E_{\ell}[m]
    :=
    \sum_{m=1}^{\infty}
    m\psi_{\ell\ell}^{\ell}(m-1,\lambda).
    \label{eq:mean_recurrence_generation}
\end{equation}

The mean recurrence generation can be expressed in terms of the dual pairing between the reproductive values and the stable population distribution at age zero as
\begin{equation}
    E_{\ell}[m]
    =
    \frac{
        \boldsymbol{v}(0)\boldsymbol{w}(0)
    }{
        v(0,\ell)w(0,\ell)
    },
    \label{eq:recurrence_dual_pairing}
\end{equation}
where
\begin{equation}
    \boldsymbol{v}(0)\boldsymbol{w}(0)
    =
    \sum_{i=1}^{n}v(0,i)w(0,i).
    \label{eq:dual_pairing}
\end{equation}

While the mean recurrence generation
characterizes the length of generational
cycles, we investigate here the frequencies
of the life histories that constitute these
cycles.

For a given reference state $\ell$, let $\mathcal{G}_{\ell}^{m}$ denote the set of first-return genealogies that originate from and return to $\ell$ after $m$ generations without visiting $\ell$ at any intermediate generation.

An element of $\mathcal{G}_{\ell}^{m}$ is
represented by
\begin{equation}
    g=(\ell=x_0,x_1,\ldots,x_m=\ell),
    \label{eq:genealogy_path}
\end{equation}
where
\[
    x_k\in\{1,\ldots,n\}\setminus\{\ell\},
    \qquad k=1,\ldots,m-1.
\]

We define the length and the reproductive
weight of genealogy $g$ as
\begin{equation}
    |g|:=m,
    \qquad
    Q(g):=
    \prod_{k=1}^{m}
    \psi_{x_kx_{k-1}}(\lambda),
    \label{eq:genealogy_weight}
\end{equation}
respectively.

Let
\[
    \mathcal{G}_{\ell}
    :=
    \bigcup_{m=1}^{\infty}
    \mathcal{G}_{\ell}^{m}
\]
denote the set of all first-return genealogies
associated with state $\ell$.

The genealogical contribution defined in
Eq.~\eqref{eq:genealogical_contribution}
can then be expressed as
\begin{equation}
    \psi_{\ell\ell}^{\ell}(m-1,\lambda)
    =
    \sum_{g\in\mathcal{G}_{\ell}^{m}}
    Q(g).
    \label{eq:genealogy_weight_sum}
\end{equation}

Consequently,
Eq.~\eqref{eq:genealogical_normalization}
can be rewritten as
\begin{equation}
    \sum_{g\in\mathcal{G}_{\ell}}Q(g)=1.
    \label{eq:path_normalization}
\end{equation}

Thus, $Q(g)$ defines a probability measure
on $\mathcal{G}_{\ell}$, and the mean
recurrence generation is equivalently
expressed as
\begin{equation}
    E_{\ell}[m]
    =
    \sum_{g\in\mathcal{G}_{\ell}}
    |g|Q(g).
    \label{eq:recurrence_path_expectation}
\end{equation}

To characterize the composition of a
genealogy in terms of individual life
histories, we define the number of occurrences
of the life history associated with
$\psi_{ij}(\lambda)$ in genealogy $g$ as
\begin{equation}
    N_{ij}(g)
    :=
    \sum_{k=1}^{|g|}
    \mathbf{1}_{\{x_{k-1}=j,\,x_k=i\}},
    \label{eq:life_history_count}
\end{equation}
where $\mathbf{1}_{\{\cdot\}}$ denotes the
indicator function.

The expected number of occurrences of this
life history within a generational cycle
associated with state $\ell$ is then defined by
\begin{equation}
    E_{\ell}[N_{ij}]
    :=
    \sum_{g\in\mathcal{G}_{\ell}}
    N_{ij}(g)Q(g).
    \label{eq:expected_life_history_count}
\end{equation}

To investigate the relationship between
the expected number of occurrences of a
life history and next-generation elasticity, we consider
perturbations of the elements of
$\Psi(\lambda)$ while keeping $\lambda$
fixed.

Let
\[
    \rho:=\rho(\Psi(\lambda))
\]
denote the spectral radius of the
next-generation matrix.

Although $\rho=1$ at the intrinsic
population growth factor, perturbations
of the matrix elements generally change
its spectral radius.

Elasticity has been widely used in population biology to quantify the proportional response of population growth to changes in demographic parameters \citep{deKroon1986,Silvertown1993,deKroon2000}. In the present study, we define next-generation elasticity as the proportional response of the spectral radius of the next-generation matrix to a proportional change in one of its elements. We establish its biological interpretation through the frequencies of life histories constituting generational cycles.

In the context of next-generation matrices, we define the next-generation elasticity of the spectral radius as
\begin{equation}
    e_{ij}
    :=
    \frac{\psi_{ij}(\lambda)}{\rho}
    \frac{\partial\rho}
         {\partial\psi_{ij}(\lambda)}.
    \label{eq:elasticity_definition}
\end{equation}

The derivative is taken with respect to an element of the next-generation matrix while holding the population growth factor $\lambda$ fixed. The condition $\rho=1$ applies at the unperturbed evaluation point. Since the spectral radius of $\Psi(1)$ gives the basic reproduction number $R_0$, next-generation elasticity evaluated at $\lambda=1$ represents the elasticity of $R_0$ with respect to the corresponding element of the next-generation matrix.

Under replacement-level demographic conditions, $\Psi$ is constructed from the normalized fertility rates. Under observed conditions with $\lambda\ne1$, $e_{ij}$ is evaluated using $\Psi(\lambda)$ and is not the elasticity of $\rho(\Psi(1))$.

\begin{theorem}[Genealogical interpretation of next-generation elasticity]
\label{thm:genealogical_elasticity}

\begingroup
\raggedright
Suppose that the next-generation matrix
$\Psi(\lambda)$ is nonnegative and irreducible,
and that $\rho(\Psi(\lambda))=1$.
\par
\endgroup

For any reference state
$\ell\in\{1,\ldots,n\}$ and any life history
associated with $\psi_{ij}(\lambda)$,
the expected number of occurrences of this
life history within a first-return genealogy
satisfies
\begin{equation}
    E_{\ell}[N_{ij}]
    =
    E_{\ell}[m]e_{ij}.
    \label{eq:expected_life_history_elasticity}
\end{equation}

Consequently, the next-generation elasticity $e_{ij}$ is
expressed as
\begin{equation}
    e_{ij}
    =
    \frac{E_{\ell}[N_{ij}]}{E_{\ell}[m]}
    =
    \frac{E_{\ell}[N_{ij}]}
         {\displaystyle
          \sum_{p=1}^{n}\sum_{q=1}^{n}
          E_{\ell}[N_{pq}]}.
    \label{eq:genealogical_reinterpretation}
\end{equation}

In particular, this relative frequency is
independent of the reference state $\ell$.

\end{theorem}

\begin{proof}

By differentiating the product in
Eq.~\eqref{eq:genealogy_weight}, we obtain
\begin{equation}
    \psi_{ij}(\lambda)
    \frac{\partial Q(g)}
         {\partial\psi_{ij}(\lambda)}
    =
    N_{ij}(g)Q(g).
    \label{eq:life_history_count_derivative}
\end{equation}

This identity also holds when
$\psi_{ij}(\lambda)=0$, since both sides
are polynomial expressions in the elements
of the next-generation matrix.

For the perturbed next-generation matrix,
the first-return normalization in
Eq.~\eqref{eq:path_normalization}
takes the form
\begin{equation}
    \sum_{g\in\mathcal{G}_{\ell}}
    \rho^{-|g|}Q(g)=1.
    \label{eq:perturbed_path_normalization}
\end{equation}

Differentiating
Eq.~\eqref{eq:perturbed_path_normalization}
with respect to $\psi_{ij}(\lambda)$
and multiplying both sides by
$\psi_{ij}(\lambda)$ yield
\begin{align}
    0
    ={}&
    -\frac{\psi_{ij}(\lambda)}{\rho}
    \frac{\partial\rho}
         {\partial\psi_{ij}(\lambda)}
    \sum_{g\in\mathcal{G}_{\ell}}
    |g|\rho^{-|g|}Q(g)
    \notag\\
    &+
    \sum_{g\in\mathcal{G}_{\ell}}
    \rho^{-|g|}
    \psi_{ij}(\lambda)
    \frac{\partial Q(g)}
         {\partial\psi_{ij}(\lambda)}.
    \label{eq:path_normalization_derivative}
\end{align}

The termwise differentiation is justified
by the strict spectral gap between
$\rho$ and the spectral radius of the
principal submatrix obtained by deleting
the $\ell$th row and column of
$\Psi(\lambda)$, which ensures local
uniform convergence of the first-return
series and its derivatives.

Substituting
Eq.~\eqref{eq:life_history_count_derivative}
into
Eq.~\eqref{eq:path_normalization_derivative}
and evaluating the resulting expression
at $\rho=1$, we obtain
\begin{equation}
    E_{\ell}[N_{ij}]
    =
    E_{\ell}[m]
    \left.
    \frac{\psi_{ij}(\lambda)}{\rho}
    \frac{\partial\rho}
         {\partial\psi_{ij}(\lambda)}
    \right|_{\rho=1}.
    \label{eq:expected_count_spectral_derivative}
\end{equation}

By the definition of elasticity in
Eq.~\eqref{eq:elasticity_definition},
this establishes
Eq.~\eqref{eq:expected_life_history_elasticity}.

Since every generation in a genealogy
is associated with one life history,
\begin{equation}
    \sum_{i=1}^{n}\sum_{j=1}^{n}
    N_{ij}(g)=|g|.
    \label{eq:total_life_history_count}
\end{equation}

Taking the expectation of both sides yields
\begin{equation}
    \sum_{i=1}^{n}\sum_{j=1}^{n}
    E_{\ell}[N_{ij}]
    =
    E_{\ell}[m].
    \label{eq:total_expected_life_history_count}
\end{equation}

Since $E_{\ell}[m]>0$,
Eq.~\eqref{eq:genealogical_reinterpretation}
follows immediately from
Eqs.~\eqref{eq:expected_life_history_elasticity}
and \eqref{eq:total_expected_life_history_count}.

Finally, because $e_{ij}$ depends only on
the next-generation matrix and not on the
reference state $\ell$, the relative
frequency in
Eq.~\eqref{eq:genealogical_reinterpretation}
is independent of $\ell$.

\end{proof}

\begingroup
\emergencystretch=1em
For the next-generation matrix evaluated
at the intrinsic population growth factor,
the spectral radius is unity, and the
next-generation elasticity can be expressed as
\par
\endgroup
\begin{equation}
    e_{ij}
    =
    \frac{
        \psi_{ij}(\lambda)v(0,i)w(0,j)
    }{
        \boldsymbol{v}(0)\boldsymbol{w}(0)
    }.
    \label{eq:elasticity_dual_pairing}
\end{equation}

Furthermore, substituting
Eqs.~\eqref{eq:recurrence_dual_pairing}
and \eqref{eq:elasticity_dual_pairing}
into
Eq.~\eqref{eq:expected_life_history_elasticity}
gives
\begin{equation}
    E_{\ell}[N_{ij}]
    =
    \frac{
        \psi_{ij}(\lambda)v(0,i)w(0,j)
    }{
        v(0,\ell)w(0,\ell)
    }.
    \label{eq:expected_life_history_explicit}
\end{equation}

\begingroup
\emergencystretch=2em
This relationship provides a genealogical
reinterpretation of next-generation elasticity.
\par
\endgroup

Rather than being interpreted solely as
a measure of the proportional response
of the spectral radius of the next-generation matrix to perturbations
of a particular life history, next-generation elasticity
also represents the expected frequency of
that life history relative to the total
expected number of life histories within
a generational cycle.

Remarkably, this relative frequency is
independent of the reference state $\ell$,
although the expected number of occurrences
itself depends on the mean recurrence
generation associated with that state.

\begin{corollary}[The most frequent life histories]
\label{cor:most_frequent_life_histories}

Under the assumptions of
Theorem~\ref{thm:genealogical_elasticity},
the most frequent life histories in terms
of their expected numbers of occurrences
are identified by
\begin{equation}
    \operatorname*{arg\,max}_{1\leq i,j\leq n}
    E_{\ell}[N_{ij}]
    =
    \operatorname*{arg\,max}_{1\leq i,j\leq n}
    e_{ij}.
    \label{eq:most_frequent_life_histories}
\end{equation}

Thus, the life histories with the greatest
next-generation elasticities are precisely those that occur
most frequently, in expectation, within
generational cycles, irrespective of the
reference state.

\end{corollary}

\begin{proof}
The result follows immediately from
Theorem~\ref{thm:genealogical_elasticity},
since $E_{\ell}[m]>0$ is independent
of $i$ and $j$.
\end{proof}

\subsection{Genealogical Analysis of Internal Migration in Japan}
\label{subsec:japan_internal_migration}

As an empirical application of the genealogical
framework developed in the preceding subsections,
we investigate the composition of generational
cycles associated with internal migration in Japan.

The construction of the multistate Leslie matrices and the underlying demographic assumptions follow the framework developed by \citet{Oizumi2022}. The demographic data sources and details of the model construction are summarized in \ref{app:input_data_matrix_construction}.

We consider the female population of Japan,
consisting of $n=47$ prefectures, each of which
corresponds to a state in the multistate
population model.

The Population Census of Japan is conducted
every five years and provides information on
the current place of residence and the place
of residence five years prior to the census
by age.

These data enable us to estimate
age-specific interprefectural migration
probabilities over five-year periods.

To maintain consistency between the temporal
resolution of the migration data and the
age structure of the population model,
we adopt five-year age groups and a time
step of five years.

The population is classified into 18 age
groups, ranging from ages 0--4 to ages
85 and over.

Following \citet{Oizumi2022}, we assume that
survival, migration, and reproduction are
represented as discrete demographic processes
over each five-year interval.

\begingroup
\raggedright
The survival-adjusted transition probabilities
are constructed from prefecture-specific
survival rates and interprefectural migration
probabilities.
\par
\endgroup

Furthermore, because the available demographic
data do not consistently identify the
relationship between maternal migration and
the initial state of offspring within each
five-year interval, we assume that offspring
inherit the prefecture of residence of their
mother at the beginning of the interval.

Accordingly, the fertility block matrices
are diagonal, and the fertility rates satisfy
\begin{equation}
    f_{ij}(a)=f_i(a)\delta_{ij},
    \label{eq:japan_diagonal_fertility}
\end{equation}
where $\delta_{ij}$ denotes the Kronecker delta.

Although the fertility block matrices are
diagonal, the next-generation matrix generally
contains nonzero off-diagonal elements because
individuals may migrate between prefectures
during their reproductive lifetimes.

Thus, $\psi_{ij}(\lambda)$ characterizes the
discounted lifetime reproductive contribution
to offspring born in prefecture $i$ by a
female whose life begins in prefecture $j$.

Using the demographic data for 2010, 2015,
and 2020,
we investigate the genealogical structure
of the population under two demographic
conditions.

First, we consider the demographic conditions
observed in each period.

Let $\lambda$ denote the dominant eigenvalue
of the multistate Leslie matrix constructed
from the observed demographic rates.

The corresponding next-generation matrix
$\Psi(\lambda)$ satisfies
\begin{equation}
    \rho(\Psi(\lambda))=1.
    \label{eq:japan_observed_condition}
\end{equation}

The genealogical quantities calculated under
this condition incorporate the effects of
the intrinsic population growth or decline
through the discounting factor $\lambda$.

Second, we consider a hypothetical demographic condition in which the population achieves replacement at the national level.

Let
\begin{equation}
    R_0:=\rho(\Psi(1))
    \label{eq:japan_basic_reproduction}
\end{equation}
denote the basic reproduction number calculated
from the observed demographic rates.

We normalize the fertility rates of all
prefectures by this common reproduction number
while keeping the survival and migration
probabilities unchanged:
\begin{equation}
    \widehat{f}_i(a)
    :=
    \frac{f_i(a)}{R_0}.
    \label{eq:japan_normalized_fertility}
\end{equation}

The resulting next-generation matrix at
replacement level is given by
\begin{equation}
    \widehat{\Psi}(1)
    =
    \frac{\Psi(1)}{R_0},
    \label{eq:japan_replacement_matrix}
\end{equation}
which satisfies
\begin{equation}
    \rho(\widehat{\Psi}(1))=1.
    \label{eq:japan_replacement_condition}
\end{equation}

Under this demographic condition, the
dominant eigenvalue of the corresponding
multistate Leslie matrix is unity.

This normalization establishes replacement
at the national level without imposing
replacement separately on each prefecture.

For each demographic condition and each
reference prefecture $\ell$, we calculate
the mean recurrence generation
$E_{\ell}[m]$ and the expected numbers
of occurrences of individual life histories
$E_{\ell}[N_{ij}]$ within first-return
genealogies.

We also calculate the next-generation elasticities $e_{ij}$
of the corresponding next-generation matrix
and identify the most frequent life histories
in terms of their expected numbers of
occurrences.

For comparison with these genealogical
quantities, we also calculate the spatial
distribution of the stable female population
under each demographic condition.
The female population of each prefecture
is summed over all age groups and expressed
as a proportion of the total female population
of Japan.

Particular attention is given to life
histories associated with $\psi_{ii}$,
in which the initial states of two
successive generations coincide, and
those associated with $\psi_{ij}$ for
$i\neq j$, in which the initial states
differ between successive generations.

By comparing these genealogical quantities
between the observed and replacement-level
demographic conditions for 2010, 2015, and 2020,
we investigate how the composition of
generational cycles differs with demographic
conditions and changes over time.

OpenAI Codex (OpenAI) assisted with the preparation of figures and tables from source data prepared by the author, using reproducible computational workflows.

\section{Results}

Table~\ref{tab:demographic_indicators} summarizes the dominant eigenvalues, basic reproduction numbers, and replacement-level stationary female populations of Japan based on the demographic conditions observed in 2010, 2015, and 2020. Both the dominant eigenvalue and the basic reproduction number were below unity in all three periods, indicating that the observed demographic conditions were insufficient to sustain the national population in the long run.

\begin{figure}[p]
\centering
\includegraphics[width=\linewidth,height=.76\textheight,keepaspectratio]{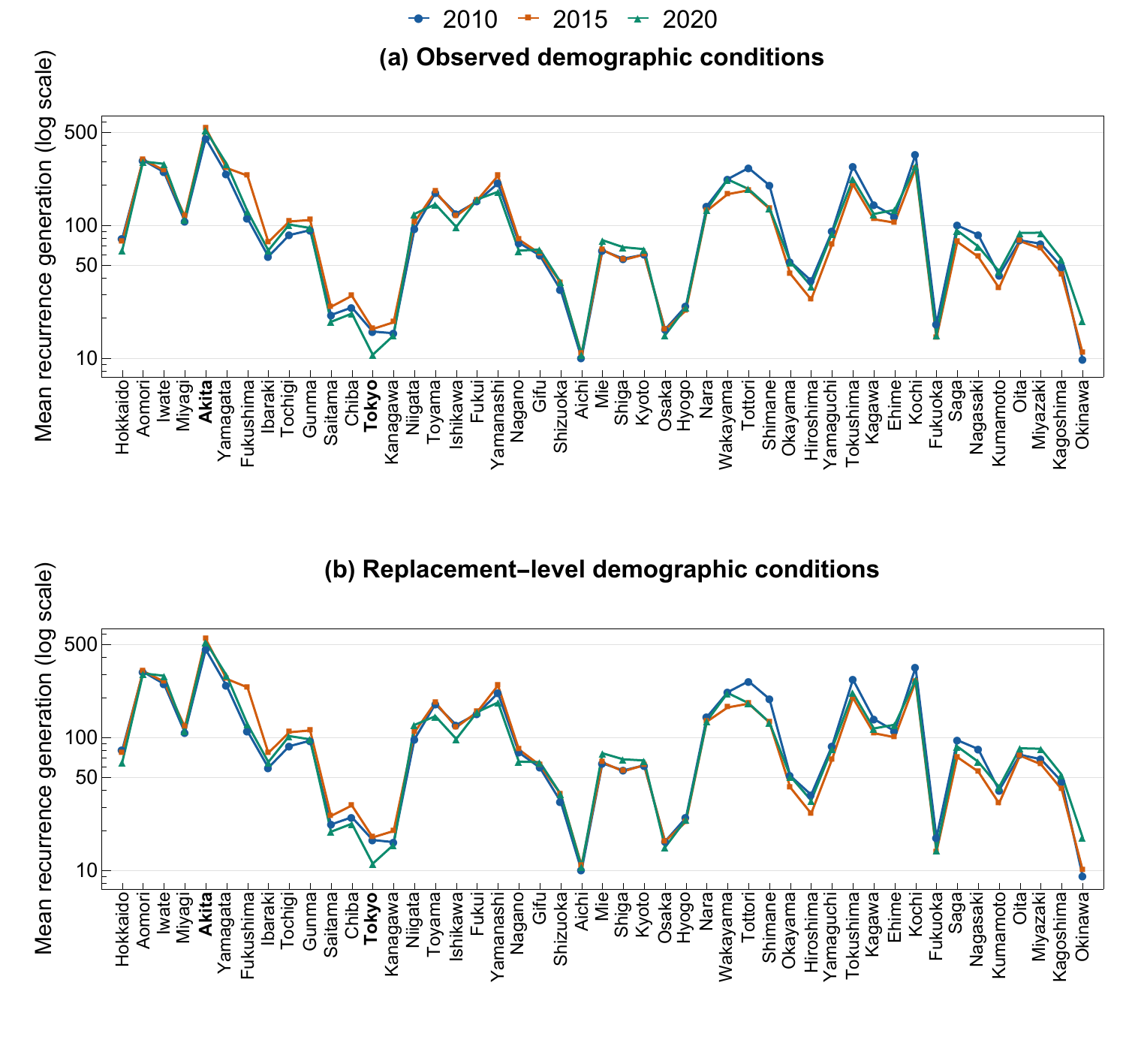}
\caption{Mean recurrence generations across the 47 prefectures of Japan in 2010, 2015, and 2020.
(a) Observed demographic conditions. (b) Replacement-level demographic conditions.
The vertical axes use a common logarithmic scale. Values are numbers of generations, not years.}
\label{fig:mean_recurrence_generations}
\end{figure}

Figure~\ref{fig:mean_recurrence_generations} shows the mean recurrence generations associated with the 47 prefectures under the observed and replacement-level demographic conditions. As reported by \citet{Oizumi2026}, substantial regional differences were observed in the mean recurrence generations. In particular, Akita Prefecture consistently exhibited the longest mean recurrence generation, requiring approximately 450--550 generations for a genealogy to return to its prefecture of origin for the first time. In contrast, Tokyo exhibited a considerably shorter mean recurrence generation, at approximately ten generations under both demographic conditions in 2020, and had the shortest mean recurrence generation among the 47 prefectures under the observed demographic conditions in that year.

\begin{figure}[p]
\centering
\includegraphics[width=\linewidth,height=.76\textheight,keepaspectratio]{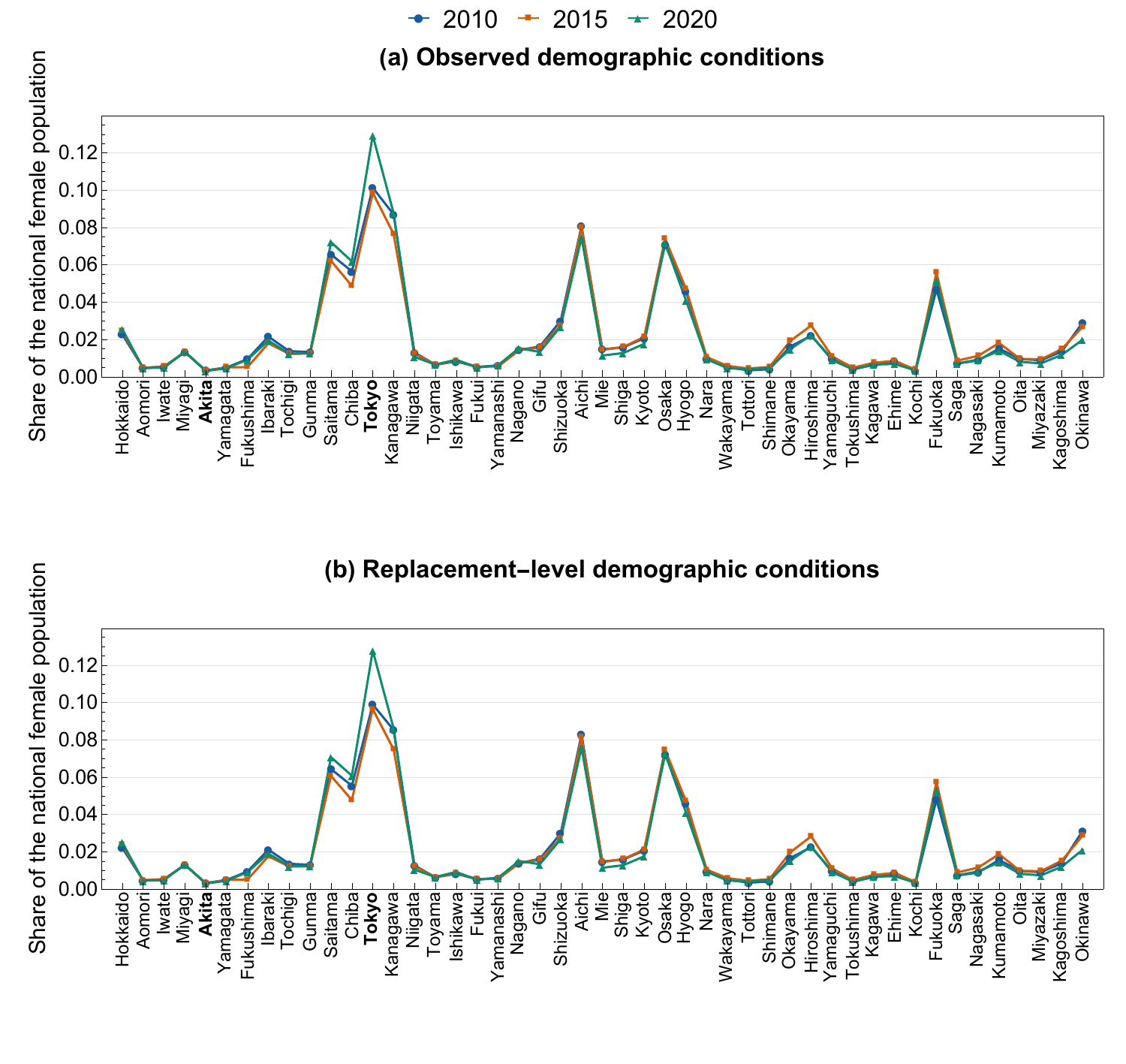}
\caption{Spatial distributions of the stable female population across the 47 prefectures of Japan in 2010, 2015, and 2020.
(a) Observed demographic conditions. (b) Replacement-level demographic conditions.
For each year and demographic condition, the female population of each prefecture is summed over all age groups and expressed as a proportion of the total female population of Japan.
The proportions sum to unity under each demographic condition.}
\label{fig:stable_female_population_shares}
\end{figure}

Comparison of Figs.~\ref{fig:mean_recurrence_generations} and~\ref{fig:stable_female_population_shares} reveals a broadly inverse relationship between the mean recurrence generation and the proportion of the stable population residing in each prefecture. Tokyo, which accounted for the largest proportion of the stable female population, exhibited a short mean recurrence generation, whereas Akita, which accounted for a considerably smaller proportion, exhibited the longest mean recurrence generation. Although the exact relationship given by Eq.~\eqref{eq:recurrence_dual_pairing} involves the stable population distribution at age zero weighted by reproductive values, rather than the stable population summed over all ages, this general tendency was observed under both demographic conditions.

Figure~\ref{fig:elasticity_heatmaps} shows the next-generation elasticities of the elements of the next-generation matrices. According to Theorem~\ref{thm:genealogical_elasticity}, these elasticities represent the relative frequencies of the corresponding life histories within generational cycles, irrespective of the reference prefecture. A prominent feature of all six matrices is the predominance of diagonal elements, indicating that life histories characterized by stasis, in which the prefectures of origin of two successive generations coincide, generally occur more frequently than life histories connecting different prefectures. Here, stasis does not necessarily imply the absence of migration during an individual's lifetime.

Despite the predominance of stasis and the broadly inverse relationship between stable population size and mean recurrence generation, the spatial distribution of the most frequent life histories did not necessarily coincide with that of the stable population. Although Tokyo accounted for the largest proportion of the stable female population in all three periods (Fig.~\ref{fig:stable_female_population_shares}), the most frequent life history was associated with Okinawa in 2010 and 2015 and with Aichi in 2020, under both the observed and replacement-level demographic conditions. Notably, even under the observed demographic conditions in 2020, when Tokyo exhibited both the largest stable population and the shortest mean recurrence generation, the most frequent life history was characterized by two successive generations originating from Aichi rather than Tokyo. Thus, neither the size of the stable population nor the length of the mean recurrence generation alone necessarily identifies the most frequent life history within generational cycles.

To illustrate the biological implications of these results, we examined the composition of first-return genealogies associated with Akita, which exhibited the longest mean recurrence generation among the 47 prefectures. Figure~\ref{fig:akita_expected_life_histories} presents the expected numbers of occurrences of individual life histories within generational cycles originating from Akita. A total of 80 distinct life histories occurred at least once in expectation under one or more of the six demographic conditions considered.

Under the observed demographic conditions in 2010 and 2015, the life history connecting two successive generations originating from Okinawa occurred approximately 40 and 42 times, respectively, within a generational cycle associated with Akita. Under the replacement-level demographic conditions, the corresponding expected numbers increased to approximately 45 and 47. In 2020, the most frequent life history was instead associated with Aichi, occurring approximately 35 times under both demographic conditions.

In addition to these predominant life histories characterized by stasis, numerous life histories connecting different prefectures occurred repeatedly within the generational cycles associated with Akita. These included life histories connecting prefectures within the so-called Tokyo metropolitan area, comprising Tokyo, Kanagawa, Saitama, and Chiba, as well as those connecting geographically distant prefectures, such as Tokyo and Fukuoka. Consequently, genealogies returning to Akita were composed not only of life histories associated with geographically neighboring prefectures but also of those distributed throughout Japan.

Importantly, Eq.~\eqref{eq:expected_life_history_elasticity} indicates that, under a given demographic condition, the expected number of occurrences of each life history is proportional to the mean recurrence generation of the reference prefecture. Although the relative frequencies of life histories are independent of the reference prefecture, genealogies associated with prefectures having longer mean recurrence generations contain greater expected numbers of occurrences of these life histories before returning to their prefectures of origin.

The contrast between Akita and Tokyo is particularly illustrative of this relationship. In 2020, the mean recurrence generation of Akita was approximately 500 generations, whereas that of Tokyo was approximately ten generations. Consequently, each life history with a positive next-generation elasticity was expected to occur approximately 50 times as often within a first-return genealogy associated with Akita as within one associated with Tokyo.

The exceptionally long mean recurrence generation of Akita therefore implies that its first-return genealogies encompass, in expectation, considerably greater numbers of individuals originating from other prefectures than do the corresponding genealogies associated with Tokyo. Viewed backward or forward along these genealogical lineages, individuals originating from Akita are thus expected to be connected to numerous ancestors or descendants originating from various prefectures throughout Japan before their lineages return to Akita. In contrast, the short mean recurrence generation of Tokyo indicates that its genealogical lineages tend to return to their prefecture of origin after considerably fewer generations.

\begin{table}[p]
\centering
\caption{Dominant eigenvalues, basic reproduction numbers, and replacement-level stationary female populations in Japan, 2010--2020.}
\label{tab:demographic_indicators}
\begin{tabularx}{\textwidth}{@{}lrr>{\raggedleft\arraybackslash}X@{}}
\toprule
Year & $\lambda$ & $R_0$ & Replacement-level stationary female population (millions)\\
\midrule
2010 & 0.9360 & 0.647 & 50.4\\
2015 & 0.9442 & 0.681 & 46.5\\
2020 & 0.9438 & 0.675 & 46.5\\
\bottomrule
\end{tabularx}
\par\medskip
\begin{minipage}{\textwidth}\small
$\lambda$ is the population growth multiplier per five-year period.
$R_0$ is the spectral radius of the unnormalized next-generation matrix $\Psi(1)$.
Stationary female populations are multiregional projections under national replacement, calculated from the female population of the corresponding census year using the model described in Section~\ref{subsec:japan_internal_migration} and \ref{app:input_data_matrix_construction}.
% Corrected copy: archived source files remain unchanged.
% See Corrected_Demographic_Analysis and MPS_TPB_Correction_Report.md.
\end{minipage}
\end{table}

\clearpage
\clearpage
\clearpage
\begin{landscape}
\begin{figure}[p]
\centering
\includegraphics[width=\linewidth,height=.74\textheight,keepaspectratio]{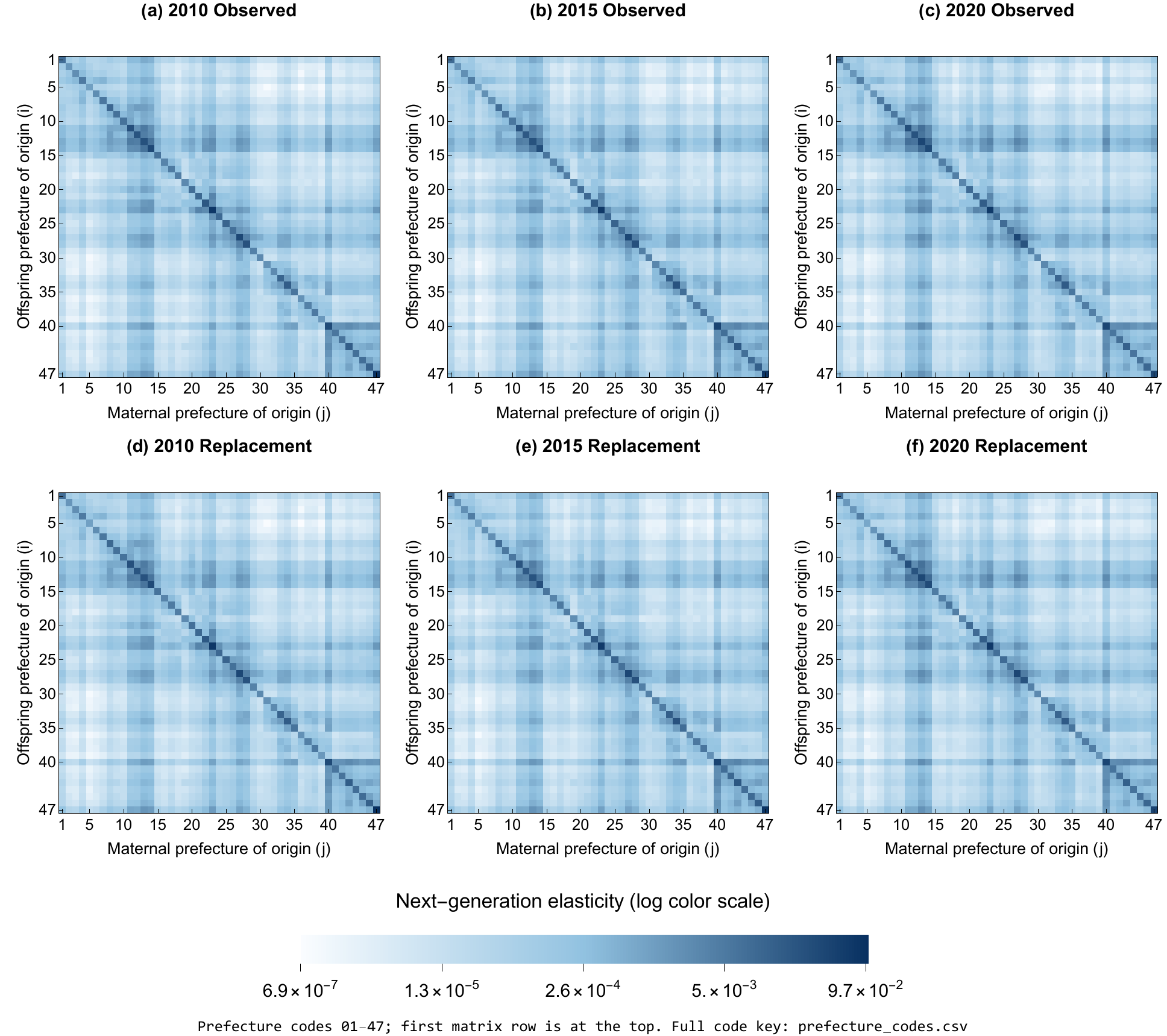}
\caption{Next-generation elasticities of the elements of the next-generation matrices for Japan in 2010, 2015, and 2020.
Panels (a--c) represent observed demographic conditions, and panels (d--f) represent replacement-level demographic conditions.
Each element corresponds to a life history connecting the prefectures of origin of two successive generations.
Rows are offspring origins $i$ and columns are maternal origins $j$, in prefecture code order from 01 (Hokkaido) to 47 (Okinawa); the first row is at the top.
Darker colors indicate greater elasticities. All panels use the same logarithmic color scale; diagonal elements are retained.}
\label{fig:elasticity_heatmaps}
\end{figure}
\clearpage
\end{landscape}
\clearpage
\clearpage
\clearpage
\begin{landscape}
\begin{figure}[p]
\centering
\includegraphics[width=\linewidth,height=.72\textheight,keepaspectratio]{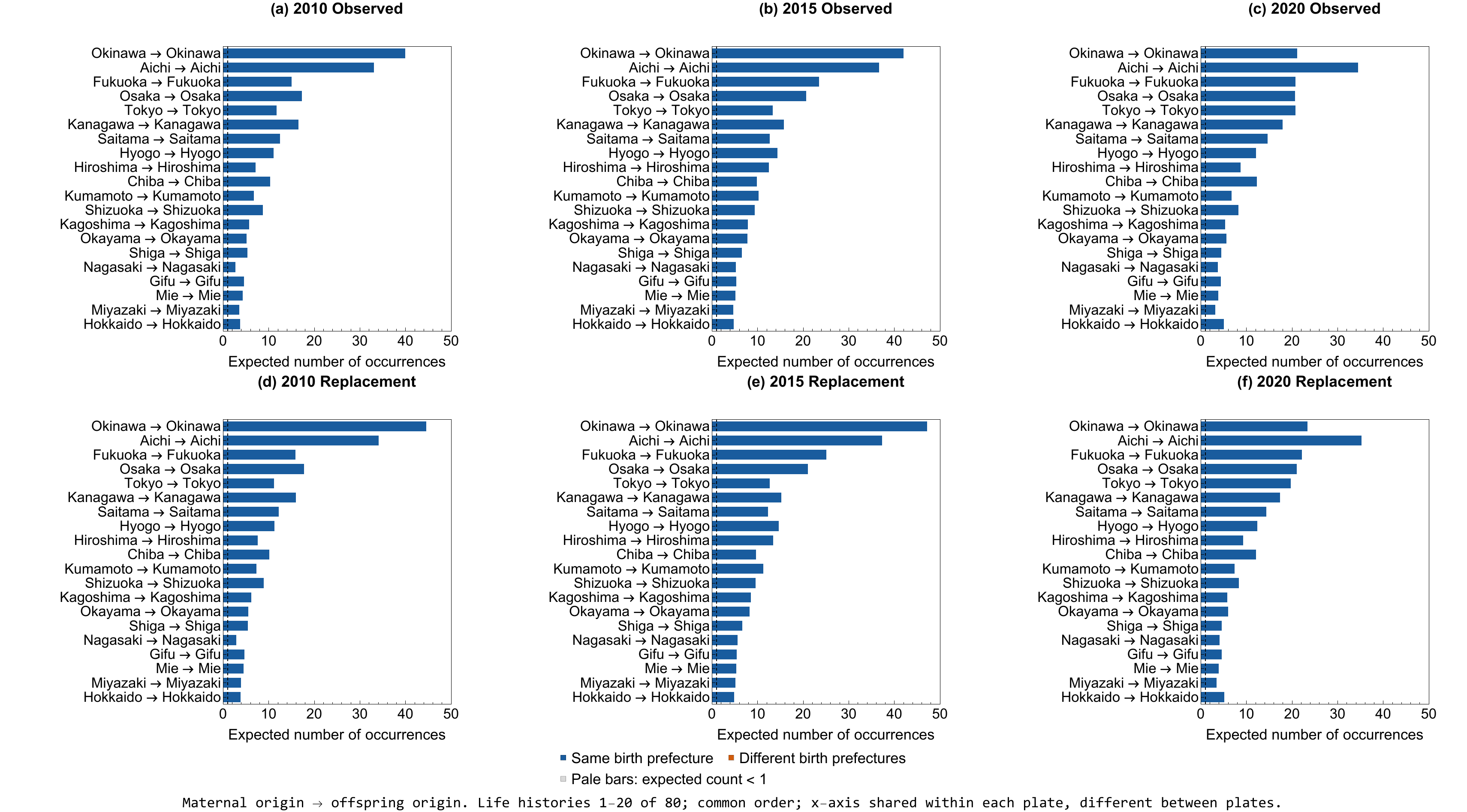}
\caption{Expected numbers of occurrences of individual life histories within first-return genealogies originating from Akita Prefecture in 2010, 2015, and 2020.
Panels (a--c) represent observed demographic conditions, and panels (d--f) represent replacement-level demographic conditions.
All 80 life histories with an expected count of at least one under any of the six conditions are included across four continued plates, in a common order.
The horizontal axis range is shared among the six panels within each plate but differs between plates to improve the visibility of life histories with smaller expected counts.
The dashed line indicates one. Pale bars indicate expected counts below one in the corresponding condition.
Blue and orange denote matching and differing birth prefectures, respectively; matching birth prefectures do not imply absence of migration during life.}
\label{fig:akita_expected_life_histories}
\end{figure}
\clearpage
\end{landscape}
\clearpage
\begin{landscape}
\begin{figure}[p]
\ContinuedFloat
\centering
\includegraphics[width=\linewidth,height=.78\textheight,keepaspectratio]{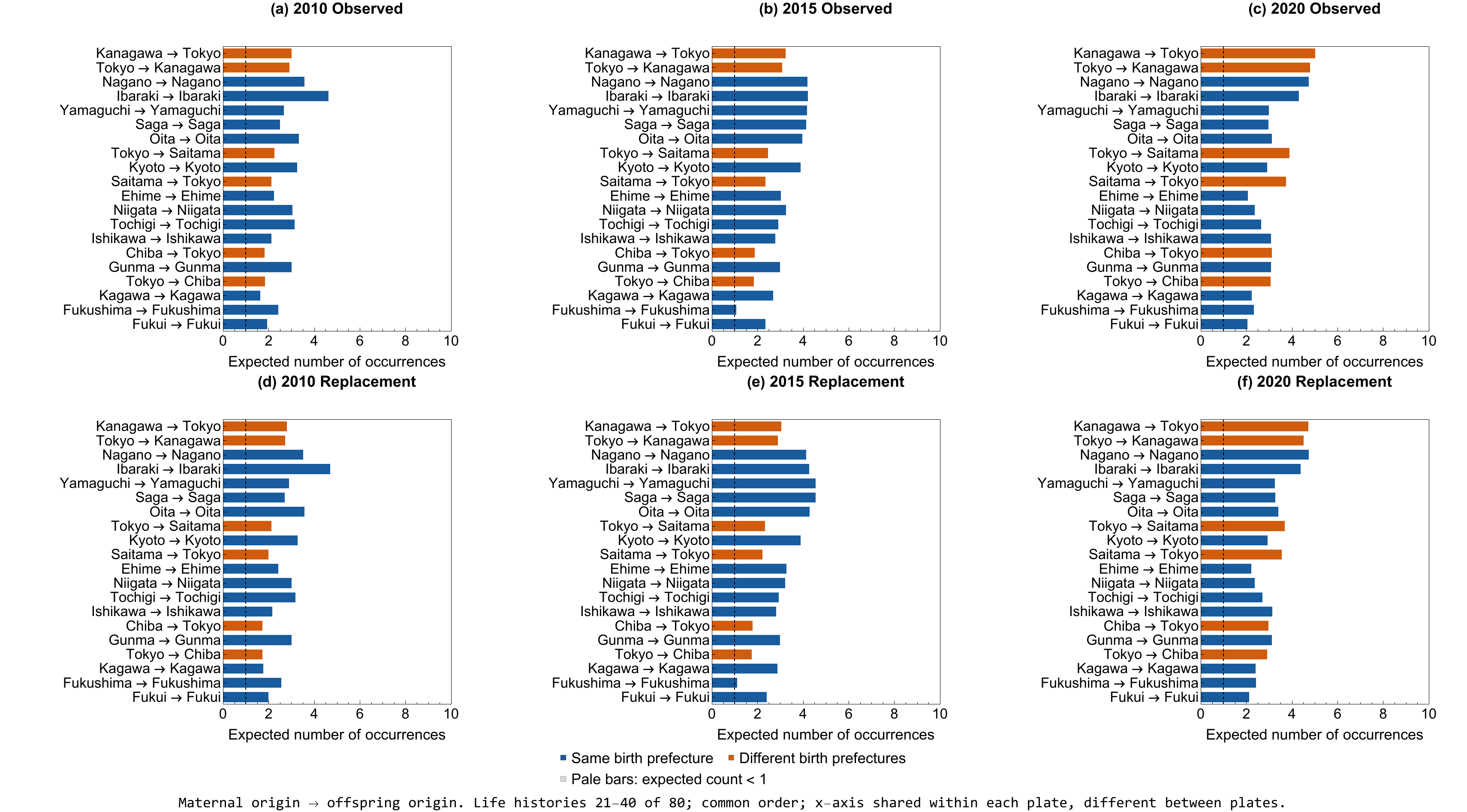}
\caption{Continued. Life histories 21--40 in the same global order. The horizontal axis range is shared among the six panels within this plate but differs from that of the preceding plate.}
\end{figure}
\clearpage
\end{landscape}
\clearpage
\begin{landscape}
\begin{figure}[p]
\ContinuedFloat
\centering
\includegraphics[width=\linewidth,height=.78\textheight,keepaspectratio]{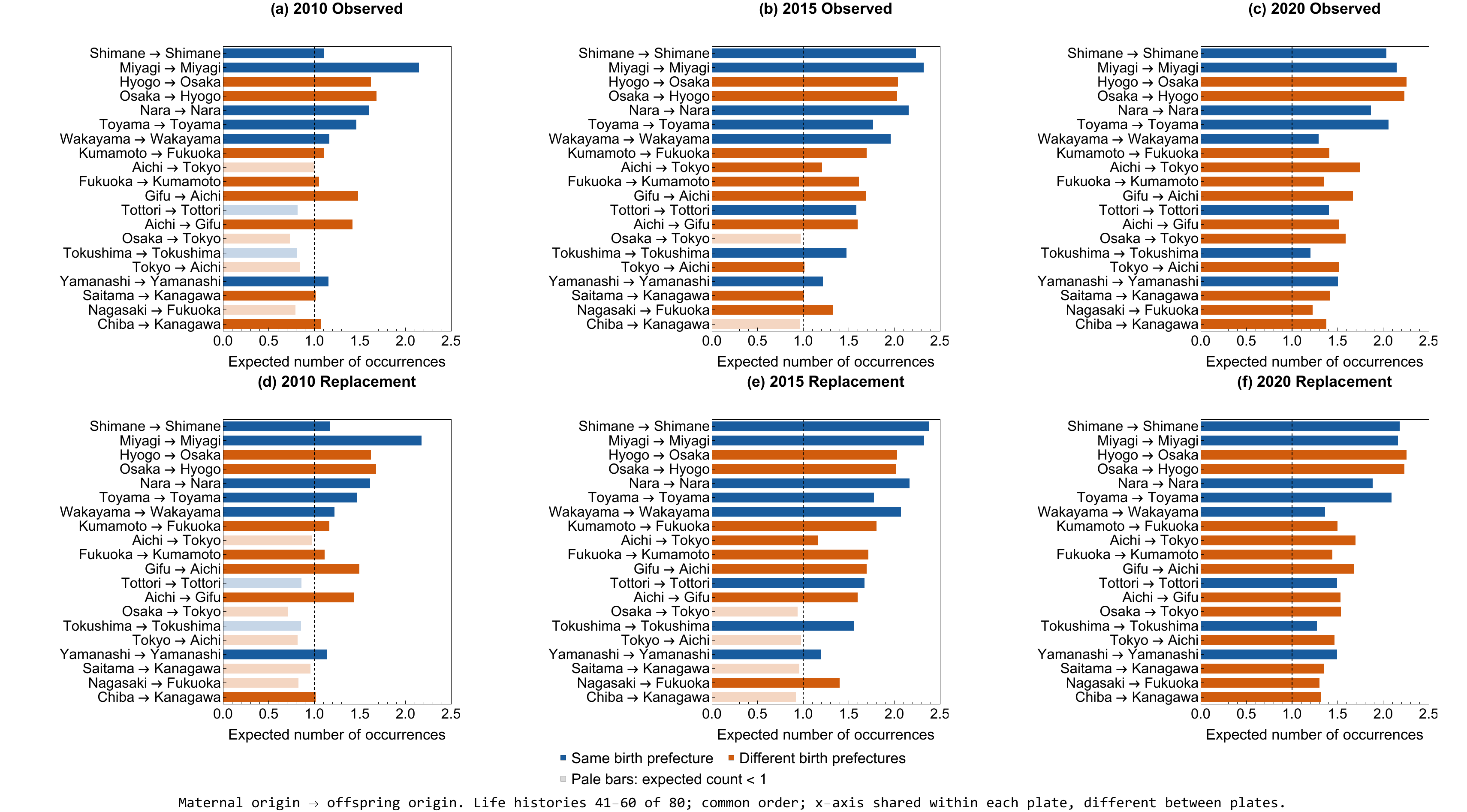}
\caption{Continued. Life histories 41--60 in the same global order. The horizontal axis range is shared among the six panels within this plate but differs from that of the preceding plate.}
\end{figure}
\clearpage
\end{landscape}
\clearpage
\begin{landscape}
\begin{figure}[p]
\ContinuedFloat
\centering
\includegraphics[width=\linewidth,height=.78\textheight,keepaspectratio]{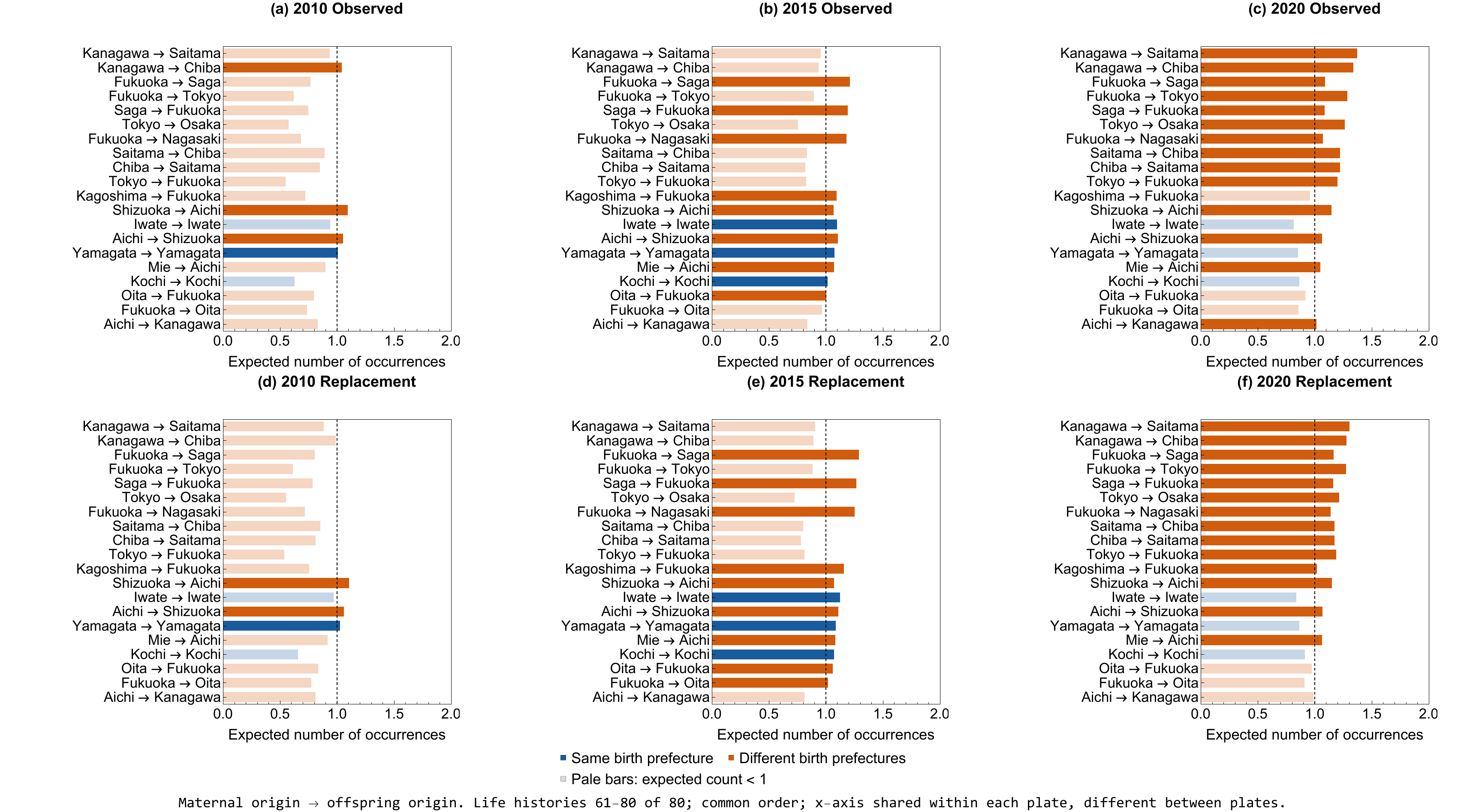}
\caption{Continued. Life histories 61--80 in the same global order. The horizontal axis range is shared among the six panels within this plate but differs from that of the preceding plate.}
\end{figure}
\clearpage
\end{landscape}

\section{Discussion}

The stable population distribution and reproductive values are fundamental quantities characterizing the long-term behavior of structured populations. Although these quantities describe the asymptotic distribution of individuals and their contributions to future population growth, respectively, their genealogical structures are not immediately apparent from the eigenvectors themselves. \citet{Oizumi2022} demonstrated that the stable population distribution and reproductive values at age zero can be explicitly represented by genealogical expansions of the elements of the next-generation matrix. \citet{Oizumi2026} further developed this framework by introducing the mean recurrence generation, thereby characterizing the expected number of generations required for a genealogy to return to its initial state. Building on these genealogical representations of the eigenvectors, the present study elucidates the composition of generational cycles in terms of the frequencies of their constituent life histories.

Growth-rate elasticity has conventionally been used to evaluate the proportional response of the dominant eigenvalue of a population projection matrix to proportional changes in demographic parameters \citep{deKroon1986,deKroon2000,Silvertown1993}. Theorem~\ref{thm:genealogical_elasticity} establishes a genealogical interpretation of next-generation elasticity as the relative frequency of life histories constituting generational cycles. Specifically, the elasticity of each element represents the expected number of occurrences of the corresponding life history within a generational cycle relative to the mean length of that cycle. Consequently, next-generation elasticity characterizes not only the response of the spectral radius of the next-generation matrix to perturbations but also the genealogical structure of a population under a given demographic condition. Furthermore, the most frequent life histories constituting generational cycles can be identified directly from the elasticities of the elements of the next-generation matrix, irrespective of the reference state.

The relationship between growth-rate elasticity and the frequency of transitions along genealogical lineages has previously been investigated by \citet{BienvenuLegendre2015} and \citet{BienvenuEtAl2017}. In their genealogical framework based on population projection matrices, transitions along a lineage may represent either demographic processes within an individual or reproductive transitions between individuals. In the present framework, demographic processes occurring throughout an individual's life are incorporated into the elements of the next-generation matrix, and each elementary transition connects the initial states of two successive generations. By employing the genealogical expansions of the stable population distribution and reproductive values at age zero, together with the first-return decomposition, the present study relates the frequency of each life history to its expected number of occurrences before a genealogy returns to a specified initial state. Thus, the genealogical interpretation of next-generation elasticity is closely connected to the genealogical structures underlying the eigenvectors of the next-generation matrix.

An important implication of the present results is that the most frequent life history does not necessarily correspond to the state accounting for the largest proportion of the stable population. The stable population distribution describes the relative abundance of individuals in different states, whereas next-generation elasticities describe the relative frequencies of life histories connecting successive generations. These quantities therefore characterize different aspects of population structure. Moreover, even the initial state associated with the shortest mean recurrence generation does not necessarily correspond to the most frequent life history. For a life history characterized by stasis, Eqs.~\eqref{eq:recurrence_dual_pairing} and~\eqref{eq:elasticity_dual_pairing} yield
\[
e_{ii}=\frac{\psi_{ii}(\lambda)}{\mathbb{E}_i[m]}.
\]
Hence, the frequency of such a life history is determined jointly by the discounted lifetime reproductive contribution to offspring sharing the same initial state and the reciprocal of the mean recurrence generation associated with that state. A short mean recurrence generation alone is therefore insufficient to ensure that the corresponding life history characterized by stasis is the most frequent. This distinction follows directly from the mathematical structure of the model and is not restricted to geographically structured populations.

The empirical results for Japan illustrate this distinction. Although Tokyo consistently accounted for the largest proportion of the stable female population, the most frequent life histories were associated with Okinawa in 2010 and 2015 and with Aichi in 2020. Even under the observed demographic conditions in 2020, when Tokyo exhibited the shortest mean recurrence generation, the most frequent life history was associated with Aichi. These results indicate that neither the relative abundance of individuals in the stable population nor the frequency with which an initial state is visited along genealogical lineages necessarily determines the most frequent life history. Rather, the frequency of a life history reflects the combined effects of the reproductive contributions represented by the elements of the next-generation matrix and the genealogical structures represented by its left and right eigenvectors.

Another prominent feature of the empirical results was the predominance of life histories characterized by stasis. In conventional matrix population models, stasis generally refers to the persistence of an individual in the same state over a projection interval. In the present framework, however, stasis refers to the recurrence of the same initial state in two successive generations. It does not necessarily imply that an individual remains in the same state throughout its life. For geographically structured populations, an individual may experience interregional migration during its lifetime and nevertheless produce offspring originating from the same region as itself. The predominance of diagonal next-generation elasticities therefore indicates the importance of the maintenance of initial states across generations, rather than the absence of migration within individual lifetimes. This distinction is particularly relevant when investigating the long-term consequences of migration for population genealogies.

Although life histories characterized by stasis were predominant, the genealogical analysis also revealed that individuals originating from a particular region may be connected to numerous individuals originating from other regions across generations. Theorem~\ref{thm:genealogical_elasticity} indicates that, under a given demographic condition, the expected number of occurrences of each life history within a generational cycle is proportional to the mean recurrence generation of the reference state. Consequently, although the relative frequencies of life histories are independent of the reference state, the expected numbers of their occurrences before returning to that state may differ considerably among reference states. The contrast between Akita and Tokyo illustrates this property. The exceptionally long mean recurrence generation associated with Akita implies that its first-return genealogies encompass, in expectation, substantially more life histories associated with other prefectures than do the corresponding genealogies associated with Tokyo. Moreover, these life histories involve not only geographically neighboring prefectures but also prefectures distributed throughout Japan.

From a biological perspective, these results reveal how the initial state of an individual is associated with the expected composition and extent of its ancestral or descendant lineages before those lineages return to the same initial state. In geographically structured populations, the consequences of migration for genealogical relationships cannot therefore be fully understood by examining migration during individual lifetimes or the spatial distribution of individuals alone. Even when life histories characterized by stasis are predominant, the accumulation of life histories connecting different initial states across generations can generate extensive genealogical connections among regions. The mean recurrence generation provides a measure of the extent of these genealogical connections, while next-generation elasticity identifies the life histories that constitute them most frequently. Their combination thus provides a means of investigating the genealogical consequences of migration and reproduction within a unified demographic framework.

The applicability of this framework is not limited to human populations or geographical states. Initial states may represent other biological characteristics, such as size at birth, phenotype, or the environmental conditions experienced at birth. Provided that the corresponding demographic processes can be represented by an irreducible next-generation matrix, the genealogical expansions and the relationships established in the present study can be employed to investigate the life histories constituting generational cycles. In such populations, the biological characteristics most frequently observed among individuals in a stable population need not correspond to those associated with the most frequent life histories across generations. The present framework therefore provides a genealogical basis for understanding how individual life histories collectively contribute to the long-term structure of populations.

The genealogical quantities derived here describe expected properties of lineages weighted by reproductive contributions under the demographic conditions defining a stable population, rather than directly observed genealogies or entire pedigrees. Each element of the next-generation matrix characterizes a life history through the initial states of two successive generations, integrating the demographic processes occurring throughout an individual's lifetime. The genealogical interpretation of next-generation elasticity thus provides a theoretical basis for understanding the life histories through which stable populations are formed and maintained across generations.

\section{Conclusion}

\begingroup
\emergencystretch=2em
The present study establishes a biological interpretation of next-generation elasticity through the genealogical structure of stable populations. By combining the genealogical representations of the stable population distribution and reproductive values with the first-return decomposition, we have demonstrated that next-generation elasticity represents the expected number of occurrences of a life history relative to the mean recurrence generation. Although the expected number of occurrences depends on the reference state, the relative frequency of each life history is independent of that state. Consequently, next-generation elasticity identifies the most frequent life histories constituting generational cycles.

The empirical analysis of internal migration in Japan demonstrates that the state accounting for the largest proportion of the stable population, the state associated with the shortest mean recurrence generation, and the state associated with the most frequent life history need not coincide. Furthermore, the contrast between Akita and Tokyo illustrates how differences in the mean recurrence generation give rise to substantial differences in the expected extent of genealogical connections across regions. These findings demonstrate that the structure of a stable population cannot be fully understood from the distribution of individuals alone. Understanding how a population is formed and maintained across generations also requires consideration of the life histories constituting its genealogies.

The empirical analysis was conducted under the assumption of a population closed to international migration and under fixed demographic conditions corresponding to each census year. International migration and temporal changes in fertility, mortality, and internal migration may alter both the recurrence and composition of population genealogies. Furthermore, the life histories considered here are characterized by the initial states of two successive generations, integrating the demographic processes occurring within individual lifetimes. A more detailed characterization of these processes would require additional demographic information and a finer representation of individual life histories.

Future research should extend the present genealogical framework to populations subject to international migration and exogenous inflows, as well as to populations experiencing temporally changing demographic conditions. Further investigation of the relationship between growth-rate elasticity and next-generation elasticity would also contribute to understanding how changes in demographic processes affect both population growth and the composition of generational cycles. Applications to biological populations structured by characteristics such as size at birth, phenotype, and environmental conditions at birth constitute another important direction. By connecting the frequencies of individual life histories with the genealogical structure of populations, the present framework provides a basis for understanding population dynamics not only in terms of the abundance and distribution of individuals, but also in terms of the life histories through which populations are reproduced across generations.
\par
\endgroup

\section*{Funding}
This work was supported by Health, Labour and Welfare Sciences Research Grants from the Ministry of Health, Labour and Welfare of Japan (Grant Number JPMH26AA2009; project title: ``Population and household projections and social restructuring focusing on diversifying household structures''). The funder had no role in the study design; the collection, analysis, and interpretation of data; the writing of the report; or the decision to submit the article for publication.

\section*{Declaration of competing interest}
The author declares that he has no known competing financial interests or personal relationships that could have appeared to influence the work reported in this paper.

\section*{CRediT authorship contribution statement}
Ryo Oizumi: Conceptualization, Methodology, Formal analysis, Investigation, Software, Validation, Visualization, Data curation, Funding acquisition, Writing -- original draft, Writing -- review \& editing.

\section*{Data availability}

All source demographic data used in this study are publicly available. The original data sources are described in Appendix A and listed in the References. The derived demographic matrices, initial population vectors, analysis code, and documentation required to reproduce the numerical results and figures are available in Zenodo \citep{Oizumi2026Data} at \url{https://doi.org/10.5281/zenodo.24742025}.

\appendix
\section{Input Data and Matrix Construction}
\label{app:input_data_matrix_construction}

The procedures for processing demographic data and constructing multiregional Leslie matrices follow \citet{Oizumi2022}. The present empirical analysis uses the same demographic data and matrices for 2010, 2015, and 2020 as \citet{Oizumi2026}. Here, we summarize the data sources, the construction of the demographic parameters, and the principal assumptions underlying the empirical analysis.

\subsection{Data Sources}
\label{app:data_sources}

Female populations by prefecture and age, and interprefectural migration by age and residence five years earlier, are taken from the 2010, 2015, and 2020 Population Census of Japan tabulations on internal migration for population \citep{Census2010,Census2015,Census2020}. The 2010 and 2015 inputs use e-Stat classification IDs 000001048107 and 000001093875; the 2020 input uses Table 1 of data set 000032168214.

Births by maternal age, the sex ratio at birth, and infant mortality are obtained from the final Vital Statistics of Japan for 2006--2020 \citep{MHLWVitalStatistics}. Prefecture-specific female survival is obtained from the 2010, 2015, and 2020 prefectural life tables \citep{MHLWLifeTable2010,MHLWLifeTable2015,MHLWLifeTable2020}. The female life-table series comprises tables 01002 through 47002 for the 47 prefectures.

\subsection{Construction of the Multistate Leslie Matrices}
\label{app:matrix_components}

A five-year time step is used for females in 47 prefectures and 18 age classes, from ages 0--4 through 80--84 and 85 years and older. Census residence histories provide migration probabilities from prefecture $j$ to prefecture $i$. Combining these with survival in the prefecture of residence at the beginning of the interval gives
\begin{equation}
    k_{ij}(a)=T_{ij}(a)p_j(a),
    \tag{A.1}
    \label{eq:appendix_survival_transition}
\end{equation}
where $T_{ij}(a)$ and $p_j(a)$ apply to initial age class $a$. The survival-adjusted state transition probability $k_{ij}(a)$ advances age class $a$ to $a+1$, as in Section~\ref{subsec:population_dynamics}.

For entry into the terminal class, movers aged 85 or older are divided by the population aged 80 or older five years earlier. No survival-migration transitions out of this class are retained. Records with previous residence abroad, unknown, or not assignable to a domestic prefecture are excluded; international migration and exogenous inflows are not included \citep{Oizumi2026}. Residence histories identify interval endpoints, rather than multiple moves within an interval.

Fertility combines the five-year mean national sex ratio at birth, infant survival in each prefecture, births by maternal age, and survival adjustments for five-year age classes. As assumed in Section~\ref{subsec:japan_internal_migration}, offspring inherit their mother's prefecture of residence at the beginning of the interval. The fertility blocks are therefore diagonal, as specified in Eq.~\eqref{eq:japan_diagonal_fertility}. Details of the demographic data processing and the construction of the multiregional Leslie matrices are given by \citet{Oizumi2022}.

\subsection{Model Construction and Demographic Conditions}
\label{app:demographic_conditions}

The resulting multiregional Leslie matrix has dimension $846\times846$ for each of 2010, 2015, and 2020, with age class as the outer index and prefecture as the inner index. The next-generation matrix defined in Section~\ref{subsec:eigensystem} has dimension $47\times47$; its elements characterize life histories connecting the initial states of two successive generations.

We examine the observed demographic conditions and the replacement-level demographic conditions defined in Section~\ref{subsec:japan_internal_migration}. The latter divide all prefectural fertility rates by the same national basic reproduction number, retaining survival and migration. This normalization imposes replacement at the national level, not separately in each prefecture. For the replacement-level stationary female populations in Table~\ref{tab:demographic_indicators}, the initial population is the prefecture-by-age female population from the corresponding census year. Only known-age counts are used, without interpolation or prorating. For the 2020 initial population, the original, non-imputed 2020 Population Census Table 2-5 (e-Stat file identifier 000032142408) provides the female age counts for the 47 entire prefectures; its reported aggregate for ages 85 years and older is used for the terminal initial class.

\section*{Acknowledgements}

The author is grateful to Kumiko Oizumi, Shin Oizumi, Ko Oizumi, and Hiroko Oizumi for their support and encouragement. The author also thanks Yuki Chino, Kensaku Kinjo, and Yoshinori Kamijima for helpful mathematical discussions.

\section*{Declaration of generative AI and AI-assisted technologies in the manuscript preparation process}
During the preparation of this work, the author used ChatGPT and OpenAI Codex to assist with translation, English language editing, and the organization of the manuscript. OpenAI Codex was also used to assist with LaTeX preparation, reference checking, the preparation of submission materials, and the preparation of figures and tables from source data prepared by the author. After using these tools, the author reviewed and edited the content as needed and takes full responsibility for the content of the published article.

\bibliographystyle{elsarticle-harv}
\bibliography{TPB_Elasticity_references}

@book{Rogers1975,
  author    = {Rogers, Andrei},
  title     = {Introduction to Multiregional
               Mathematical Demography},
  publisher = {John Wiley},
  year      = {1975}
}

@article{Inaba1986,
  author  = {Inaba, Hisashi},
  title   = {On the Discrete Model of
             Multiregional Demographic Growth},
  journal = {Journal of Population Problems},
  year    = {1986},
  number  = {179},
  pages   = {1--15},
  note    = {; No. 179; PMID: 12268070}
}

@article{Oizumi2022,
  author  = {Oizumi, Ryo and Inaba, Hisashi
             and Takada, Takenori
             and Enatsu, Youichi
             and Kinjo, Kensaku},
  title   = {Sensitivity analysis on the declining
             population in {Japan}: Effects of
             prefecture-specific fertility and
             interregional migration},
  journal = {PLOS ONE},
  year    = {2022},
  volume  = {17},
  number  = {9},
  pages   = {e0273817},
  doi     = {10.1371/journal.pone.0273817}
}

@article{Oizumi2026,
  author = {Oizumi, Ryo and Kinjo, Kensaku
            and Chino, Yuki},
  title = {Migration Genealogies in Multiregional
           Stable Populations: First-Return
           Decompositions, Recurrence,
           and Sensitivity},
  journal = {arXiv preprint arXiv:2609.34100},
  year = {2026},
  doi = {10.48550/arXiv.2609.34100},
  eprint = {2609.34100},
  archivePrefix = {arXiv},
  url = {https://arxiv.org/abs/2609.34100}
}

@article{deKroon1986,
  author = {de Kroon, Hans and Plaisier, Anton
            and van Groenendael, Jan
            and Caswell, Hal},
  title = {Elasticity: The Relative Contribution
           of Demographic Parameters to
           Population Growth Rate},
  journal = {Ecology},
  year = {1986},
  volume = {67},
  number = {5},
  pages = {1427--1431},
  doi = {10.2307/1938700}
}

@article{Silvertown1993,
  author = {Silvertown, Jonathan
            and Franco, Miguel
            and Pisanty, Irene
            and Mendoza, Ana},
  title = {Comparative Plant Demography:
           Relative Importance of Life-Cycle
           Components to the Finite Rate of
           Increase in Woody and Herbaceous
           Perennials},
  journal = {Journal of Ecology},
  year = {1993},
  volume = {81},
  number = {3},
  pages = {465--476},
  doi = {10.2307/2261525}
}

@article{deKroon2000,
  author = {de Kroon, Hans
            and van Groenendael, Jan
            and Ehrl{\'e}n, Johan},
  title = {Elasticities: A Review of Methods
           and Model Limitations},
  journal = {Ecology},
  year = {2000},
  volume = {81},
  number = {3},
  pages = {607--618},
  doi = {10.1890/0012-9658(2000)081[0607:EAROMA]2.0.CO;2}
}

@article{BienvenuLegendre2015,
  author  = {Bienvenu, Fran{\c{c}}ois and Legendre, St{\'e}phane},
  title   = {A new approach to the generation time in matrix population models},
  journal = {The American Naturalist},
  year    = {2015},
  volume  = {185},
  number  = {6},
  pages   = {834--843},
  doi     = {10.1086/681104}
}

@article{BienvenuEtAl2017,
  author  = {Bienvenu, Fran{\c{c}}ois and Ak{\c{c}}ay, Erol and Legendre, St{\'e}phane and McCandlish, David M.},
  title   = {The genealogical decomposition of a matrix population model with applications to the aggregation of stages},
  journal = {Theoretical Population Biology},
  year    = {2017},
  volume  = {115},
  pages   = {69--80},
  doi     = {10.1016/j.tpb.2017.04.002}
}

@misc{Census2010,
  author = {{Statistics Bureau of Japan}},
  title = {{2010 population census of Japan: Tabulation on internal migration for population}},
  year = {2012},
  howpublished = {[Data set]. Tokyo: Ministry of Internal Affairs and Communications. Retrieved December 1, 2026, from \url{https://www.e-stat.go.jp/stat-search/database?cycle=0&layout=datalist&page=1&tclass1=000001048107&tclass2val=0&toukei=00200521&tstat=000001039448}}
}

@misc{Census2015,
  author = {{Statistics Bureau of Japan}},
  title = {{2015 population census of Japan: Tabulation on internal migration for population}},
  year = {2017},
  howpublished = {[Data set]. Tokyo: Ministry of Internal Affairs and Communications. Retrieved December 1, 2026, from \url{https://www.e-stat.go.jp/stat-search/database?cycle=0&layout=datalist&page=1&tclass1=000001093875&tclass2val=0&toukei=00200521&tstat=000001080615}}
}

@misc{Census2020,
  author = {{Statistics Bureau of Japan}},
  title = {{2020 population census of Japan: Tabulation on internal migration for population, Table 1}},
  year = {2022},
  howpublished = {[Data set]. Tokyo: Ministry of Internal Affairs and Communications. Retrieved December 1, 2026, from \url{https://www.e-stat.go.jp/stat-search/files?page=1&layout=datalist&toukei=00200521&tstat=000001136464&cycle=0&tclass1=000001136470&stat_infid=000032168214&tclass2val=0}}
}

@misc{MHLWVitalStatistics,
  author = {{Ministry of Health, Labour and Welfare, Japan}},
  title = {{Vital statistics of Japan, final data, 2006--2020}},
  year = {n.d.},
  howpublished = {[Data set]. Retrieved December 1, 2026, from \url{https://www.mhlw.go.jp/toukei/list/81-1.html}}
}

@misc{MHLWLifeTable2010,
  author = {{Ministry of Health, Labour and Welfare, Japan}},
  title = {{2010 prefectural life tables: Female life tables for the 47 prefectures}},
  year = {2013},
  howpublished = {[Data set]. e-Stat. Retrieved from \url{https://www.e-stat.go.jp/stat-search/files?cycle=7&layout=datalist&tclass1=000001060945&tclass2=000001060867&tclass3val=0&toukei=00450012&tstat=000001031336}}
}

@misc{MHLWLifeTable2015,
  author = {{Ministry of Health, Labour and Welfare, Japan}},
  title = {{2015 prefectural life tables: Female life tables for the 47 prefectures}},
  year = {2017},
  howpublished = {[Data set]. e-Stat. Retrieved from \url{https://www.e-stat.go.jp/stat-search/files?cycle=7&layout=datalist&tclass1=000001060945&tclass2=000001109755&tclass3val=0&toukei=00450012&tstat=000001031336}}
}

@misc{MHLWLifeTable2020,
  author = {{Ministry of Health, Labour and Welfare, Japan}},
  title = {{2020 prefectural life tables: Female life tables for the 47 prefectures}},
  year = {2022},
  howpublished = {[Data set]. e-Stat. Retrieved from \url{https://www.e-stat.go.jp/stat-search/files?cycle=7&layout=datalist&tclass1=000001060945&tclass2=000001172687&tclass3val=0&toukei=00450012&tstat=000001031336}}
}

@book{Inaba2017,
  author    = {Inaba, Hisashi},
  title     = {Age-Structured Population Dynamics in Demography and Epidemiology},
  publisher = {Springer},
  address   = {Singapore},
  year      = {2017},
  doi       = {10.1007/978-981-10-0188-8}
}

@article{Leslie1945,
  author = {Leslie, P. H.},
  title = {On the Use of Matrices in Certain Population Mathematics},
  journal = {Biometrika},
  year = {1945}, volume = {33}, number = {3}, pages = {183--212},
  doi = {10.1093/biomet/33.3.183}
}

@book{Caswell2001,
  author = {Caswell, Hal},
  title = {Matrix Population Models: Construction, Analysis, and Interpretation},
  edition = {Second}, publisher = {Sinauer Associates},
  address = {Sunderland, MA}, year = {2001}, isbn = {9780878930968}
}

@article{Crouse1987,
  author = {Crouse, Deborah T. and Crowder, Larry B. and Caswell, Hal},
  title = {A Stage-Based Population Model for Loggerhead Sea Turtles and Implications for Conservation},
  journal = {Ecology}, year = {1987}, volume = {68}, number = {5}, pages = {1412--1423},
  doi = {10.2307/1939225}
}

@article{FrancoSilvertown2004,
  author = {Franco, Miguel and Silvertown, Jonathan},
  title = {A Comparative Demography of Plants Based upon Elasticities of Vital Rates},
  journal = {Ecology}, year = {2004}, volume = {85}, number = {2}, pages = {531--538},
  doi = {10.1890/02-0651}
}

@article{Wakamoto2012,
  author = {Wakamoto, Yuichi and Grosberg, Alexander Y. and Kussell, Edo},
  title = {Optimal Lineage Principle for Age-Structured Populations},
  journal = {Evolution}, year = {2012}, volume = {66}, number = {1}, pages = {115--134},
  doi = {10.1111/j.1558-5646.2011.01418.x}
}

@article{KobayashiSughiyama2015,
  author = {Kobayashi, Tetsuya J. and Sughiyama, Yuki},
  title = {Fluctuation Relations of Fitness and Information in Population Dynamics},
  journal = {Physical Review Letters}, year = {2015}, volume = {115}, number = {23}, pages = {238102},
  doi = {10.1103/PhysRevLett.115.238102}
}

@article{Sughiyama2019,
  author = {Sughiyama, Yuki and Nakashima, So and Kobayashi, Tetsuya J.},
  title = {Fitness Response Relation of a Multitype Age-Structured Population Dynamics},
  journal = {Physical Review E}, year = {2019}, volume = {99}, number = {1}, pages = {012413},
  doi = {10.1103/PhysRevE.99.012413}
}

@article{Nozoe2017,
  author = {Nozoe, Takashi and Kussell, Edo and Wakamoto, Yuichi},
  title = {Inferring Fitness Landscapes and Selection on Phenotypic States from Single-Cell Genealogical Data},
  journal = {PLOS Genetics}, year = {2017}, volume = {13}, number = {3}, pages = {e1006653},
  doi = {10.1371/journal.pgen.1006653}
}

@article{Yamauchi2022,
  author = {Yamauchi, Shunpei and Nozoe, Takashi and Okura, Reiko and Kussell, Edo and Wakamoto, Yuichi},
  title = {A Unified Framework for Measuring Selection on Cellular Lineages and Traits},
  journal = {eLife}, year = {2022}, volume = {11}, pages = {e72299},
  doi = {10.7554/eLife.72299}
}

@misc{Oizumi2026Data,
  author = {Oizumi, Ryo},
  title = {{Replication Data and Code for "A Biological Reinterpretation of Next-Generation Elasticity: The Most Frequent Life Histories in Generational Cycles"}},
  year = {2026},
  howpublished = {Version 1.0. Zenodo},
  doi = {10.5281/zenodo.24742025}
}

\end{document}